%% file: main.tex
\documentclass[10pt,letterpaper,twocolumn]{article}
\usepackage[T1]{fontenc}
\usepackage[utf8]{inputenc}
\usepackage[letterpaper,hmargin=26.2mm,top=26.5mm,bottom=26.7mm,includefoot,footskip=17pt]{geometry}
\usepackage{amsmath,amssymb}
\usepackage{newtxtext,newtxmath}
\usepackage[protrusion=false]{microtype}
\usepackage{graphicx,booktabs,array,tabularx}
\usepackage{caption,algorithm,algpseudocode}
\usepackage{titlesec,enumitem,cite}
\usepackage{placeins,balance}
\usepackage{xurl}
\usepackage[unicode,hidelinks]{hyperref}
\hypersetup{
  pdftitle={AnchorMap: Loss Detection and Multi-Packet Recovery for Adaptive Packet Spraying},
  pdfauthor={Zhen Yang and Tian Pan},
  pdfsubject={Loss detection in multipath RDMA},
  pdfkeywords={packet spraying, multipath transport, loss detection, ACK coalescing, selective retransmission},
  pdfdisplaydoctitle=true}
\renewcommand{\small}{\fontsize{10pt}{11.25pt}\selectfont}
\titleformat{\section}{\fontsize{12pt}{14pt}\selectfont\bfseries\raggedright\hyphenpenalty=10000\exhyphenpenalty=10000\relax}{\thesection}{.85em}{}
\titleformat{\subsection}{\fontsize{10.5pt}{12pt}\selectfont\bfseries\raggedright\hyphenpenalty=10000\exhyphenpenalty=10000\relax}{\thesubsection}{.85em}{}
\titlespacing*{\section}{0pt}{10pt plus 2pt minus 2pt}{4pt}
\titlespacing*{\subsection}{0pt}{8pt plus 2pt minus 1pt}{3pt}
\setlist[enumerate]{leftmargin=1.65em,topsep=4pt,itemsep=3pt,parsep=0pt,partopsep=0pt}
\newcommand{\sref}[1]{\hyperref[sec:#1]{Section~\ref*{sec:#1}}}
\newcommand{\fig}[1]{Figure~\ref{fig:#1}}
\newcommand{\ap}{\mbox{APtr-32}}
\newcommand{\off}{\mbox{A-SweepOff}}
\newcommand{\sender}{\mbox{Sender-EV}}
\newcommand{\psnpath}{\mbox{PSN-PATH}}
\newcommand{\us}{\,\mu\mathrm{s}}
\newcommand{\lead}[1]{\par\smallskip\noindent\textbf{#1.}\enspace\ignorespaces}
\newcommand{\pic}[3][1]{%
  \begin{figure}[!htbp]
  \centering\includegraphics[width=#1\linewidth]{figures/#2.pdf}
  \caption{#3}\label{fig:#2}
  \end{figure}}
\newcommand{\widepic}[3][.96]{%
  \begin{figure*}[!t]
  \centering\includegraphics[width=#1\linewidth]{figures/#2.pdf}
  \caption{#3}\label{fig:#2}
  \end{figure*}}
\newcommand{\affiliationmark}{\raisebox{4.35pt}{\fontsize{9pt}{9pt}\selectfont 1}}
\newcommand{\paperauthors}{%
  \begingroup
  \centering\fontfamily{ptm}\fontsize{12pt}{14.5pt}\selectfont
  Zhen Yang\affiliationmark\hspace{15.5pt}Tian Pan\affiliationmark\par
  \affiliationmark{}Beijing University of Posts and Telecommunications\par
  \{\href{mailto:yangz@bupt.edu.cn}{yangz}, \href{mailto:pan@bupt.edu.cn}{pan}\}@bupt.edu.cn\par
  \endgroup}
\makeatletter
\let\tabinput\@@input
\makeatother
\begin{document}
\twocolumn[{%
  \centering
  \vspace*{5pt}
  {\fontsize{14pt}{16.8pt}\selectfont\bfseries
    AnchorMap: Loss Detection and Multi-Packet Recovery\\
    for Adaptive Packet Spraying\par}
  \vspace{11.63pt}
  \paperauthors
  \vspace{13.63pt}
}]
{\centering\fontsize{12pt}{14pt}\selectfont\bfseries Abstract\par}
\vspace{4pt}
\noindent
In a multipath remote direct memory access (RDMA) flow, a gap in packet sequence numbers (PSNs) may indicate loss or cross-path reordering. A later packet on the same order-preserving path can resolve this ambiguity. With adaptive packet spraying, the sender selects an entropy value (EV) for each packet based on congestion feedback. The interval between uses of an EV varies, so the receiver cannot infer from PSNs alone which packets shared an EV. The sender records each packet's EV, but a coalesced acknowledgment (ACK) may omit a packet that has already arrived.

AnchorMap decouples loss detection from load balancing by combining the sender's EV choices with the receiver's record of arrivals. After selecting an EV, the sender encodes two PSN offsets in a four-byte data header extension. The offsets identify the last two packets sent on that EV, when available. If original packets on each EV arrive in order, the receiver can detect the loss of the immediate predecessor with one bitmap lookup. If that packet is missing, the receiver can check the second predecessor immediately, without waiting for a retransmission. An isolated loss requires only a direct retransmission request. If both packets are missing, a single negative acknowledgment (NACK) requests both retransmissions and directs the sender to scan backward for earlier unacknowledged packets on that EV. Ordinary ACKs require no per-EV search. The design reuses a vendor-specific field in Ultra Ethernet Transport (UET), adding no bytes to the NACK header.

In simulations with fixed round-robin spraying and 16 consecutive losses on one EV, a single NACK triggers retransmission of all 16 packets before timeout. The NACK requests the last two directly, and the scan finds the preceding 14. Enabling the scan reduces flow completion time from $491.85\us$ to $346.72\us$.

\smallskip
{\small\noindent\textbf{Keywords.}\enspace Packet spraying, multipath transport, loss detection, ACK coalescing, selective retransmission.\par}

\setlength{\abovedisplayskip}{5pt plus 2pt minus 1pt}
\setlength{\belowdisplayskip}{5pt plus 2pt minus 1pt}
\setlength{\abovedisplayshortskip}{3pt plus 2pt}
\setlength{\belowdisplayshortskip}{4pt plus 2pt minus 1pt}
\input{introduction}
\input{background_and_motivation}
\input{anchormap_system_design}
\input{overhead_and_correctness_analysis}
\input{experimental_evaluation}
\input{related_work}
\input{conclusion}
\FloatBarrier
\balance
\begingroup
\small
\let\origthebibliography\thebibliography
\renewcommand{\thebibliography}[1]{\origthebibliography{#1}%
  \interlinepenalty=10000\relax
  \setlength{\itemsep}{2.8pt plus .5pt minus .5pt}%
  \setlength{\parsep}{0pt}%
  \setlength{\rightskip}{0pt plus 1.9em}}
\bibliographystyle{unsrt}
\bibliography{ref}
\endgroup
\end{document}

%% file: introduction.tex
\section{Introduction}\label{sec:intro}

Packet spraying lets a single remote direct memory access (RDMA) flow use the bandwidth of several paths concurrently~\cite{mprdma}. A packet delayed in a queue on one path can be overtaken by several packets sent on other paths. To the receiver, the resulting gap in packet sequence numbers (PSNs) looks just like a loss. Requesting a retransmission as soon as a gap appears risks duplicating a packet still in flight. Waiting for a timeout can leave the flow stalled long after the network has dropped the packet.

The receiver can often make the decision sooner by comparing packets that took the same path. The sender assigns each packet an entropy value (EV), which switches use along with other header fields to select the next hop. We assume that, within a flow, original packets sent on the same EV follow the same path and arrive in order. If a later packet on that EV arrives while an earlier one is still missing, the receiver can declare the earlier packet lost. The difficulty is that the missing packet's header would have told the receiver which EV it used.

\pic{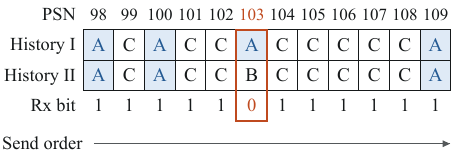}{Two transmission histories for one flow. Letters denote EVs. The bottom row shows the receive bitmap shared by both histories when packet 109 arrives.}

In \fig{histories}, packet 109 arrives on EV~A and the only gap in the receive bitmap is at 103. In history~I, packet 103 also used A, so it should have arrived before 109. The receiver can request 103 immediately. In history~II, packet 103 used B and could still be in flight. The last packet sent on A before 109 was 100, which has already arrived. The arriving PSN, its EV, and the receive bitmap are identical in both histories. Only history~I justifies a retransmission request for 103.

With fixed round-robin spraying over $K$ distinct EVs, the receiver can compute which packets shared an EV. Starting with the second round, the last packet sent on the same EV as packet $p$ is always $p-K$. This regularity comes at a cost. The sender assigns the same number of packets to each EV even when some paths have less bandwidth available than others. Adaptive spraying changes how often each EV is used to account for these differences. Multipath Reliable Connection (MRC) temporarily skips EVs associated with congestion~\cite{mrc}. Recycled Entropy Packet Spraying (REPS) preferentially reuses EVs returned in acknowledgments (ACKs) without congestion marks~\cite{reps}. The PSN gap between successive uses of an EV can therefore grow or shrink. No fixed offset identifies the packet to check.

The sender records its choice of EV for each packet but learns about arrivals only through feedback. In one method described in the Ultra Ethernet Transport (UET) specification~\cite{ueslots}, a newly acknowledged packet prompts the sender to look for earlier unacknowledged packets on the same EV. We call our implementation of this method \sender{}. Besides adding a search to ACK processing, this approach is sensitive to ACK coalescing. Suppose two packets arrive in order on the same EV. The second triggers a coalesced ACK that acknowledges it explicitly. The first may lie beyond both the cumulative acknowledgment and the range of the selective acknowledgment (SACK) bitmap. To the sender, this is indistinguishable from the loss of the first packet. If the ACK for the first packet arrives too late to cancel the retransmission, the sender sends a redundant copy.

The receiver has an up-to-date bitmap of arrivals~\cite{irn} but needs to know which bits to inspect. \psnpath{} assigns PSNs to logical path indices, which we call slots, in round-robin order. A fixed PSN offset identifies the preceding packet in a slot as long as its path has not changed~\cite{psn}. Ordered Chaos distributes packets across subflows in round-robin order and checks for losses within each subflow~\cite{chaos}. Both rely on a predictable rotation of slots or subflows. Themis distributes the work across two top-of-rack switches. The source switch selects paths in round-robin order by PSN, and the destination switch uses forwarding records to filter retransmission requests caused by reordering~\cite{themis}. Can the endpoints combine the sender's path choices with the receiver's record of arrivals without constraining the order in which the sender selects EVs?

When the sender selects A for packet 109 in \fig{histories}, it knows which packet in the flow last used A. That packet is the \emph{immediate predecessor} of 109 on A. If 109 identifies its predecessor, the receiver can resolve the ambiguity with one bitmap lookup. In history~I, 109 points to 103, which is missing, so the receiver requests 103. In history~II, 109 points to 100, which has already arrived. The arrival of 109 alone cannot establish that 103 was lost.

Now keep the EV assignments in history~I and suppose that both 100 and 103 are lost. Packet 109 still points to 103, but the reference to 100 disappears with 103. If a retransmitted copy of 103 carries that reference, the receiver can discover the loss of 100 when the copy arrives. Recovering 100 this way requires another round of feedback. The sender could avoid this delay by searching earlier records on every loss report, but it would incur an extra lookup even for an isolated loss.

In \textbf{AnchorMap}, the second predecessor tells the receiver when to request a search. After selecting an EV, the sender encodes up to two predecessor offsets in a four-byte data header extension. Both offsets are relative to the current PSN. In history~I, packet 109 carries offsets 6 and 9, identifying $109-6=103$ and $109-9=100$. The receiver checks 103 first and checks 100 only if 103 is missing. A set bit for 100 means that the loss of 103 is isolated, so the receiver requests only 103. If both bits are clear, at least two consecutive packets on A were lost, even if 101 and 102 arrived normally on~C. \emph{The first predecessor identifies a loss. The second determines whether to search for more.}

A single negative acknowledgment (NACK) can now request both retransmissions and start a \textbf{backward scan} for earlier losses. For each unacknowledged packet, the sender stores the PSN gap to its immediate predecessor on the same EV. The NACK needs to carry only one PSN, 103. The endpoints agree to reuse two bits in UET's existing vendor-specific field. One bit requests retransmission of the second predecessor, and the other requests a scan. This encoding adds no bytes to the NACK header. The sender reads the gap of 3 stored for 103 to recover $103-3=100$. It then starts the scan at 100 and follows the gap of 2 in that record to reach $100-2=98$. The sender can check 98 while the retransmissions of 103 and 100 are still in flight.

The receiver has established that 103 and 100 were lost, so the sender can queue them for retransmission immediately. The NACK says nothing about whether 98 arrived. Retransmitting it immediately would expose the sender to the same acknowledgment lag that affects \sender{}. For each packet found by the scan, the sender therefore checks whether a guard interval has elapsed since the original transmission. An ACK for 98 during the interval ends the scan. Once the interval has elapsed, the sender queues 98 and continues backward only if 98 is still unacknowledged and eligible for retransmission. An ACK that arrives after the guard interval can still cancel a queued retransmission until the sender transmits the copy. The sender updates its history on each original transmission. Ordinary ACKs require no search for unacknowledged packets by EV.

Although AnchorMap places no fixed schedule on EV selection, detecting a loss still requires a later arrival on the same EV. Recovery may depend on a timeout if the sender stops using that EV, a required offset is out of range, or a NACK is lost. We use fixed round-robin spraying in UET HTSim to control EV reuse intervals. Our experiments isolate the effects of ACK coalescing and backward scanning and do not measure performance under adaptive scheduling. With the ACK policy in \sref{ack} and a coalescing threshold of 16 packets, 28.15\% of retransmissions in our \sender{} baseline are redundant. We observe no redundant retransmissions with AnchorMap or \psnpath{}. Per 1,000 original packets, AnchorMap incurs 4.99 auxiliary sender lookups, compared with 4.96 for \psnpath{} and 355.21 for \sender{}. In a separate experiment with 16 consecutive losses on one EV, enabling the scan reduces flow completion time from $491.85\us$ to $346.72\us$ (\sref{burst}).

We make three contributions.
\begin{enumerate}[label=(\arabic*),leftmargin=1.65em]
\item \textbf{Cooperative loss detection for adaptive packet spraying.}
AnchorMap decouples loss detection from load balancing. The sender identifies the two most recent packets on the EV it has selected, and the receiver checks their arrival status locally. Under per-EV ordering, this lets the receiver detect loss without knowing the routing sequence in advance. Both endpoints can offload this logic to their network interface cards (NICs) without switch upgrades.

\item \textbf{On-demand backward scanning for consecutive losses.}
At most two bitmap lookups per arrival let the receiver decide whether to request a scan. An isolated loss requires no search for earlier packets. When both predecessors are missing, a single NACK can trigger recovery of an entire run of losses on the same EV. The sender avoids per-EV searches during ordinary ACK processing.

\item \textbf{Analysis and evaluation of recovery and processing overhead.}
We analyze the correctness of loss detection, the cost of sender lookups, and the conditions for recovering consecutive losses. In simulations with fixed round-robin spraying and 16 consecutive losses on one EV, the sender retransmits all 16 packets before timeout in response to a single feedback message (\sref{burst}).
\end{enumerate}

%% file: background_and_motivation.tex
\section{Background and Motivation}\label{sec:bg}

Whether packet 103 should arrive before 109 in \fig{histories} depends on the paths the two packets take. We first explain how ordering within a path helps detect loss (\sref{ordering}). We then compare round-robin and adaptive spraying from the receiver's perspective (\sref{adaptive}), examine the limitations of existing mechanisms (\sref{existing}), and derive our design goals (\sref{motivation}).

\subsection{Multipath transport and loss detection}\label{sec:ordering}

In high-performance data centers, RDMA is moving from single-path transport over lossless networks toward multipath transport over lossy networks~\cite{irn,mprdma,psn}. Packet spraying lets a flow use several links concurrently, but packet loss and cross-path reordering can leave identical gaps in the PSN sequence. If a packet is lost, an immediate retransmission request can avoid the wait for a timeout. If it is still in flight, the same request can cause a redundant retransmission.

\widepic{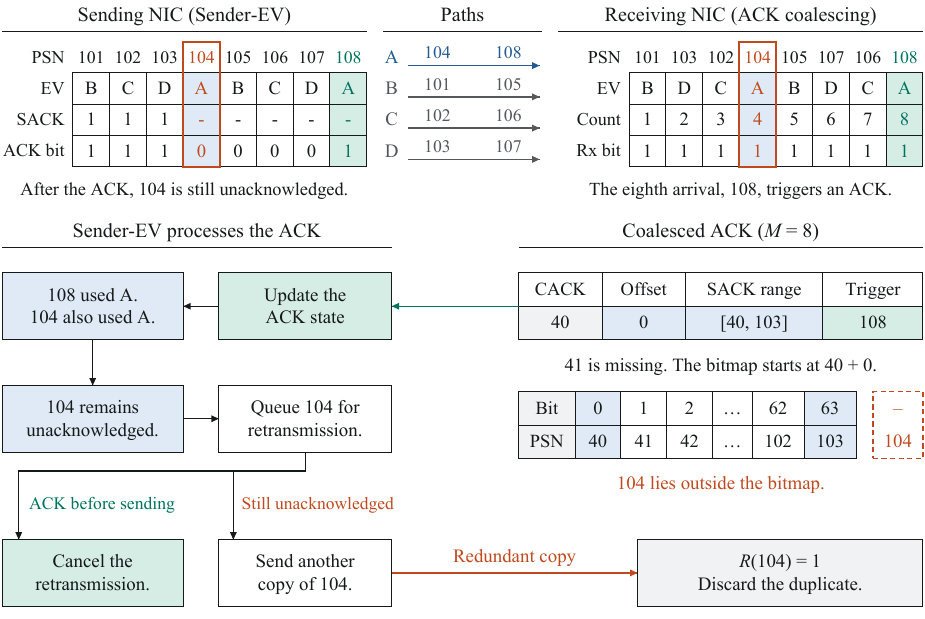}{Cross-path reordering and acknowledgment lag. Packet 103 arrives before 102, although neither is lost. Packet 104 arrives before 108 on the same path, but the ACK triggered by 108 omits 104. As a result, \sender{} queues 104 for retransmission.}

Consider packets 102 and 103, sent in that order in \fig{detection}. If both traverse the same order-preserving path, the receiver can declare 102 lost as soon as 103 arrives without it. With packet spraying, however, 103 arrives on path D while 102 is still in flight on path C. An immediate request could duplicate 102.

The first packet to follow 102 on path C is 106. If C preserves order and 102 is still missing when 106 arrives, the receiver can declare 102 lost. We assume that original packets sent with the same EV in a given direction of a flow traverse the same path in order~\cite{psn,chaos} and that the receiving NIC updates its bitmap in arrival order. We do not compare packets across EVs, even when different EVs map to the same path.

We define \textbf{predecessors} and \textbf{successors} by the order of original transmissions on the same EV. In history~I of \fig{histories}, 103 is the \textbf{immediate predecessor} of 109, and 100 is its \textbf{second predecessor}. Losing 100 and 103 constitutes \textbf{consecutive losses} on that EV even if 101 and 102 arrive normally.

\subsection{From round-robin to adaptive packet~spraying}\label{sec:adaptive}

How can the receiver tell that 102 is the immediate predecessor of 106 in \fig{detection}? Consider round-robin packet spraying~\cite{spray}. In this example, the sender uses B, C, D, and A for packets 101 through 104, respectively, and repeats that order for 105 through 108. Packets 102 and 106 use C in successive rounds. Their PSNs differ by the number of packets in one round.

More generally, the sender cycles through $K$ distinct EVs in a fixed order, using each once per round. Since the PSN increases by one per original packet, the immediate predecessor of packet $p$ is $p-K$ from the second round onward. Knowing the period $K$ suffices for the receiver to check its bitmap without tracking individual routing decisions.

Fixed round-robin spraying assigns the same number of packets to each EV, although the paths may have different amounts of available bandwidth. Suppose all packets have the same size and four EVs map to four separate 100~Gb/s paths. Each path carries 8 of every 32 packets of a 320~Gb/s flow, or 80~Gb/s. If the available bandwidth on B drops to 50~Gb/s, the aggregate available bandwidth is still 350~Gb/s, yet an equal split overloads B. Assigning 5 packets to B and 9 to each of the other paths puts 50~Gb/s on B and 90~Gb/s on each remaining path, sustaining the full rate.

To redistribute those three packets, the sender can skip B in some rounds. Adaptive spraying uses congestion feedback to adjust how often each EV is selected. MRC temporarily removes a congested EV from consideration~\cite{mrc}. REPS caches the EVs returned in unmarked ACKs, reuses the oldest valid entry first, and selects an EV at random when no valid entry remains~\cite{reps}.

Skipping one EV can change the reuse intervals of other EVs as well. Suppose 101 through 104 follow the routes in \fig{detection}, but the sender skips congested B for 105 and chooses C. The next packet after 102 on C is now 105, shortening the gap from 4 to 3. Suppose 101 is still in flight and 102 has been lost when 105 arrives. A receiver that still checks $105-4=101$ would incorrectly declare 101 lost and miss the actual loss of 102.

Even knowing the current EV does not identify the previous packet that used it. In both histories in \fig{histories}, packet 109 uses A and the receive bitmaps are identical. Packet 103 uses A in history~I and B in history~II. The receiver must therefore check 103 in history~I and 100 in history~II.

\subsection{Existing fast loss detection mechanisms and~their~limitations}\label{sec:existing}\label{sec:coalescing}\label{sec:rxbaseline}

\widepic{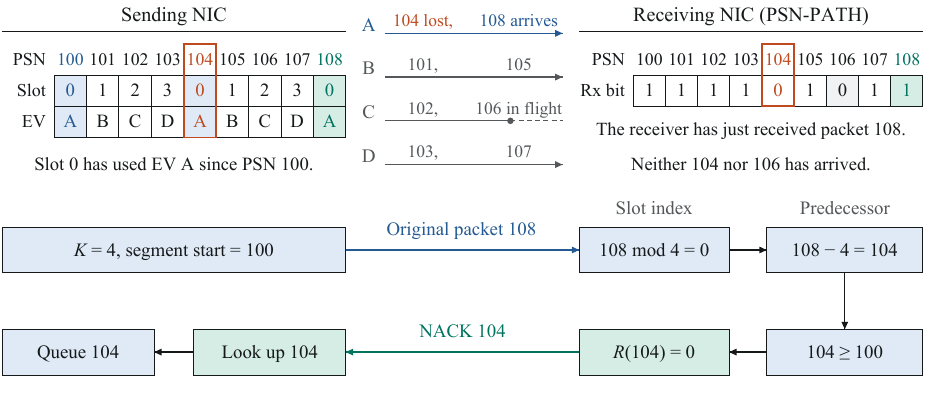}{Receiver-side loss detection in \psnpath{}. The routing sequence is the same as in \fig{detection}, but 104 is lost and 106 is still in flight. On receiving 108, the receiver requests only 104, which shares its logical slot.}

\lead{Sender-side detection}The sender can look up a packet's predecessors because it selected the path. UET describes a method for EV-based loss detection~\cite{ueslots}. We call our baseline implementation \sender{}. On receiving an ACK, the sender first updates its acknowledgment state. It then uses newly acknowledged packets to find earlier unacknowledged packets sent with the same EV.

The risk is that the order in which the sender learns about arrivals can differ from the actual arrival order. In \fig{detection}, the four paths share one counter and the ACK coalescing threshold is $M=8$. Packet 104 arrives fourth. Packet 108 arrives eighth and triggers an ACK that explicitly acknowledges 108. Whether that ACK also covers 104 depends on the cumulative acknowledgment and the SACK bitmap.

Packet 41 is missing, so the cumulative acknowledgment remains at $C=40$. In the example algorithm in Section~3.5.12.4.3 of the UET specification~\cite{ueslots}, the 64-bit SACK bitmap starts at $C+\sigma$, where $\sigma$ is a signed offset. In this example the tracked base at the preceding ACK was 40. The highest PSN received by then, 100, fell within $[40,103]$, so the base did not advance. For the current ACK, $\sigma=0$, bit~0 corresponds to 40, and bit~63 corresponds to 103. The tracker advances to 104 only after the receiver sends this ACK.

Consequently, 108 is acknowledged while the earlier arrival, 104, remains unacknowledged. \sender{} queues 104 for retransmission. If its acknowledgment arrives too late, the sender transmits an extra copy. With $M=4$, 104 would itself trigger the first ACK in this batch. Timely delivery of that ACK would avoid the redundant retransmission.

Falcon's Recent Acknowledgement (RACK) mechanism compares transmission times within the range covered by the feedback bitmap. It retransmits an unacknowledged packet only after a prescribed interval has elapsed since transmission~\cite{falcon}. This gives late ACKs time to arrive but can also delay recovery from genuine losses.

\lead{Receiver-side detection}The \psnpath{} sender assigns PSN $p$ to logical path index (slot) $\ell=p\bmod K$~\cite{psn}. Each of the $K$ slots can change paths independently. The header carries the remapping boundary $\mathrm{FPSN}_{\ell}$, the first PSN sent on the slot's current path. The receiver checks $p-K$ only if $p-K\ge\mathrm{FPSN}_{\ell}$.

In \fig{psnpath}, slot~0 has used EV~A since PSN~100, the segment start ($\mathrm{FPSN}_0$). When 108 arrives, the receiver finds $108-4=104$ missing and requests its retransmission. Packet 106 uses another slot and may still be in flight.

Ordered Chaos distributes packets across subflows in round-robin order and detects loss within each subflow at the receiver~\cite{chaos}. Both designs allow path changes, but the receiver still relies on a fixed rotation of logical slots or subflows to infer the predecessor.

\lead{Switch-assisted detection}Some commodity NICs that receive 105 while waiting for 104 send a NACK naming only 104. In Themis, the source ToR selects paths in round-robin order by PSN, and the destination ToR uses its forwarding records to identify 105 as the packet that triggered the NACK~\cite{themis}. If the two packets used different paths, the destination ToR suppresses the NACK and continues to track 104. If 104 arrives first, it clears the record. If 108 arrives first on the path assigned to 104, the ToR generates a replacement NACK.

\begin{table*}[!t]
\centering\small
\caption{Routing and deployment requirements of loss detection mechanisms.}\label{tab:comparison}
\setlength{\tabcolsep}{3pt}
\begin{tabular*}{\linewidth}{@{\extracolsep{\fill}}lcccc@{}}
\toprule
Method & \shortstack{Detection\\location} & Path selection & \shortstack{Reads receive\\bitmap} & \shortstack{Endpoint-only\\deployment}\\
\midrule
\sender{} & Sender & Unrestricted & No & Yes\\
Falcon & Sender & Unrestricted & No & Yes\\
\psnpath{} & Receiver & Restricted & Yes & Yes\\
Ordered Chaos & Receiver & Restricted & Yes & Yes\\
Themis & ToR-assisted & Restricted & No & No\\
\midrule
\textbf{AnchorMap} & Mainly receiver & Unrestricted & Yes & Yes\\
\bottomrule
\end{tabular*}
\par\smallskip
\begin{minipage}{\linewidth}\small
Unrestricted path selection means that the PSN need not predetermine the path. A bitmap read refers to direct access to the receiving NIC's bitmap for loss detection. Endpoint-only deployment requires no switch changes.
\end{minipage}
\end{table*}

The existing endpoint schemes in Table~\ref{tab:comparison} either depend on timely acknowledgments or assume a fixed rotation. Comparing Figures~\ref{fig:detection} and~\ref{fig:psnpath} shows that one bitmap lookup suffices if the receiver knows that 104 should arrive before 108. How can the receiver establish that order when congestion feedback allows the sender to skip an EV or reuse it early?

\subsection{Motivation}\label{sec:motivation}

When the sender selects an EV for 108, it knows that the immediate predecessor is 104. Including that PSN in 108 tells the receiver which bit to check. This observation leads to five design goals.

\begin{enumerate}[label=(\arabic*)]
\item \textbf{Recover quickly and accurately.} Silent drops generate no explicit notification. Waiting for a timeout increases tail latency, while mistaking a gap due to cross-path reordering for a loss wastes bandwidth on redundant retransmissions.
\item \textbf{Work with existing network infrastructure.} Themis requires cooperation between both ToRs. Offloading loss detection to the endpoint NICs preserves existing forwarding behavior without switch upgrades.
\item \textbf{Decouple loss detection from load balancing.} In \fig{histories}, the sender knows the predecessor of 109, but its acknowledgment information may lag. The receiver knows which packets have arrived but does not know whether to check 103 or 100. It needs the actual predecessor while the sender retains the freedom to route each packet independently.
\item \textbf{Improve recovery from consecutive losses.} Suppose 100 and 103 are lost in history~I. If each packet identifies only its immediate predecessor, the information pointing to 100 disappears with 103. The receiver should be able to request both packets when 109 arrives.
\item \textbf{Bound header and processing overhead.} Identifying more predecessors increases header size and the number of bitmap positions the NIC may have to inspect. Both should have fixed upper bounds independent of the length of a loss run.
\end{enumerate}

\noindent\textbf{How can we detect losses quickly and accurately on each path at low cost while preserving the load balancer's freedom to route individual packets?}

%% file: anchormap_system_design.tex
\section{AnchorMap System Design}\label{sec:design}

After the load balancer selects an EV, AnchorMap uses 4~bytes to identify the two most recent packets on that EV. The receiver checks at most two bitmap positions and asks the sender to search further only when both packets are missing (\sref{overview}). We describe how the sender encodes the offsets (\sref{encoding}), how the receiver requests retransmissions (\sref{receiver}), and how the sender finds earlier unacknowledged packets (\sref{sweep}).

\subsection{Design rationale and architecture}\label{sec:overview}

In history~I of \fig{histories}, suppose 109 identified only 103. On finding 103 missing, the receiver could ask the sender to check 100 on its behalf. That would avoid waiting for a retransmission of 103, but it would also add a sender lookup for every isolated loss.

\widepic{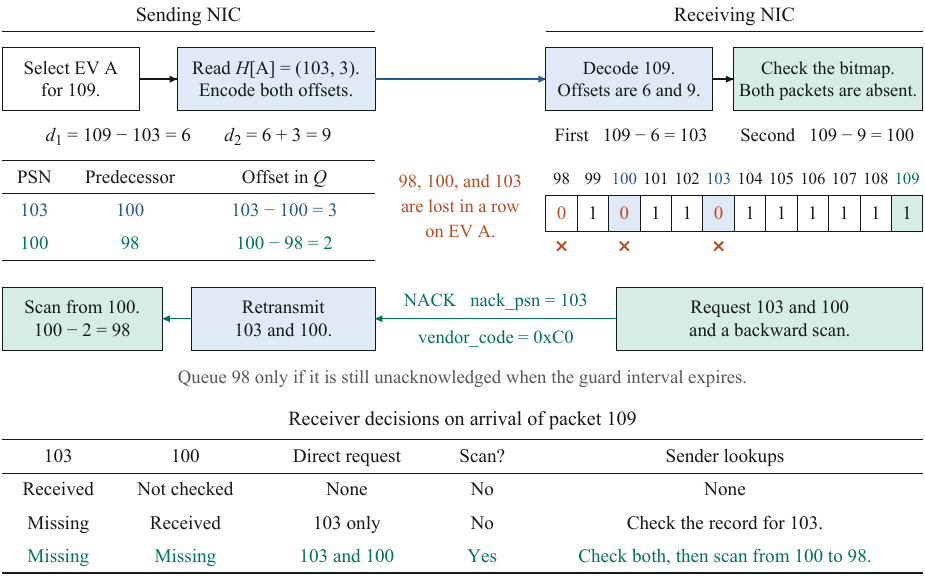}{Recovery after the consecutive losses of 98, 100, and 103 in history~I of \fig{histories}. The sender constructs the header of 109 from history table $H$. On receiving 109, the receiver requests 103 and 100 and asks the sender to use record $Q[100]$ to find 98. The table shows the actions at both endpoints for the three possible outcomes of the checks.}

Figure~\ref{fig:architecture} shows our approach. Packet 109 identifies both 103 and 100. The receiver checks 103 first and stops if it has arrived. If 103 is missing but 100 has arrived, only 103 needs retransmission. If both are missing, the loss run may extend back to 98 or earlier.

In the last case, a single NACK directly requests retransmission of 103 and 100. It also instructs the sender to start at 100 and scan backward through the transmission records for that EV. The second PSN thus allows the receiver both to identify the loss of 100 immediately and to decide whether the sender should look for 98.

The receiver has established that 103 and 100 are missing, so the sender can schedule them for immediate retransmission. Packet 98, found by the scan, may already have arrived and still be unacknowledged, just like 104 in \fig{detection}. We apply an \textbf{acknowledgment guard interval} only to packets found during the scan. The sender schedules a retransmission only if the packet remains unacknowledged after this interval has elapsed since its original transmission.

\subsection{Encoding predecessor PSNs}\label{sec:encoding}

Within a unidirectional flow, 32-bit PSNs increase in the order of original transmission. We use ordinary PSN ordering over a range that does not cross a wraparound. Let $p$ be the PSN of an original packet and $e_p$ its EV. Packet $i$ is a predecessor of $p$ if and only if
\begin{equation}
 i<p\quad\text{and}\quad e_i=e_p .
 \label{eq:order}
\end{equation}

Let $a_1$ and $a_2$ be the largest and second-largest PSNs satisfying~\eqref{eq:order}. To avoid carrying two full PSNs in every packet, the sender encodes both offsets relative to the current PSN $p$,
\begin{equation}
 d_1=p-a_1,\qquad d_2=p-a_2 .
 \label{eq:encode}
\end{equation}
For example, packet 109 carries $109-103=6$ and $109-100=9$. The receiver can recover each predecessor PSN independently.

\pic{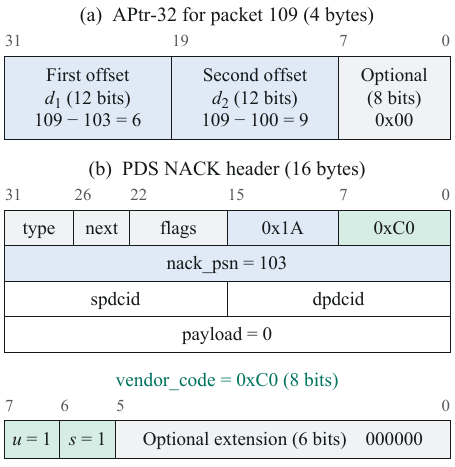}{Packet 109 and the extended NACK it triggers. Both offsets are relative to 109. In the Packet Delivery Sublayer (PDS) NACK header, \emph{next} denotes \texttt{next\_hdr} and \texttt{nack\_psn} identifies 103. Bits $u$ and $s$ request retransmission of the second predecessor and a backward scan, respectively. Both optional extensions are zero.}

The receive window bounds the required offsets. If $p$ and both predecessors are in a window of size $W$, then
\begin{equation}
 1\le d_1<d_2\le W-1 .
 \label{eq:widths}
\end{equation}
With $W=4096$, each offset fits in 12 bits. If a predecessor does not exist or the difference exceeds 4095, the sender sets the corresponding field to zero. If $d_1=0$, then $d_2=0$ as well.

The two offsets occupy 24 bits. For word alignment, we use a 32-bit header extension, \ap{}. The upper 24 bits hold $d_1$ followed by $d_2$. The lower 8 bits are reserved for extensions and default to zero. The value for packet 109 in \fig{fields}(a) is \texttt{0x00600900}. The routing hash excludes this field.

\lead{Computing both offsets at the sender}Before transmitting 109 in \fig{architecture}, history entry $H[A]$ need only store 103 and its first offset, $103-100=3$. The sender computes $109-103=6$ and adds 3 to obtain the second offset, 9.

Let $\delta[x]$ denote the first offset of packet $x$ at its original transmission. If $H[e_p]$ is invalid, the sender sets both offsets to zero. Otherwise, it reads $a_1$ and $\delta[a_1]$. Since $a_2$ is the immediate predecessor of $a_1$, when both offsets are valid we have
\begin{equation}
 d_1=p-a_1,\qquad d_2=d_1+\delta[a_1].
 \label{eq:history}
\end{equation}
The sender sets $d_1$ to zero if $p-a_1$ exceeds 4095. It retains a 13-bit sum when adding the offsets and sets $d_2$ to zero if either addend is zero or the sum exceeds 4095.

The addition in~\eqref{eq:history} depends on $d_1$, but the history update need not wait for $d_2$. Once the NIC accepts a request for an original transmission, it can write $(p,d_1)$ to $H[e_p]$, set the valid bit, and store $\delta[p]=d_1$. The next pipeline stage adds $d_1$ to the previously read $\delta[a_1]$. If the next packet reuses that EV before the write completes, the NIC can forward the new entry directly. Retransmissions leave the history table unchanged.

\begin{algorithm}[!t]
\caption{Receiver processing on first receipt of original packet $p$}\label{alg:receive}
\begin{algorithmic}
\State $\mathsf{miss}(x)\equiv (F\le x<F+W)\land (R(x)=0)$
\State \textbf{if} the ordering condition fails \textbf{then return}
\State \textbf{if} $d_1=0$ or $\max(d_1,d_2)>p$ \textbf{then return}
\State \textbf{if} $0<d_2\le d_1$ \textbf{then return}
\State $a_1\gets p-d_1$
\State \textbf{if} $\neg\mathsf{miss}(a_1)$ \textbf{then return}
\State $u\gets 0,\ s\gets 0$
\If{$d_2>0$}
  \State $a_2\gets p-d_2$
  \If{$\mathsf{miss}(a_2)$}
    \State $u\gets 1$, and set $s\gets 1$ if scanning is enabled
  \EndIf
\EndIf
\State $c\gets128u+64s$
\State Send $\mathsf{NACK}(\mathtt{0x1A},a_1,c)$
\end{algorithmic}
\end{algorithm}

\subsection{Receiver-side loss detection and retransmission~requests}\label{sec:receiver}

When packet $p$ arrives, its offsets locate the predecessors in the receive bitmap $R$ shared across EVs. Let $F$ be the first PSN that has yet to arrive. All packets below $F$ have arrived. For any $x$ in the window $[F,F+W)$, the bit $R(x)$ records whether $x$ has arrived.

The receiving NIC first updates the receive state for the current packet. It checks predecessors only on the first receipt of an original packet and only when the ordering condition holds. The NIC skips the check if $d_1=0$ or if $d_2$ is nonzero and no greater than $d_1$. For the nonzero offsets it computes
\begin{equation}
 a_1=p-d_1,\qquad a_2=p-d_2\quad(d_2>0).
 \label{eq:decode}
\end{equation}
If $d_2=0$, the receiver checks only $a_1$. If either subtraction would yield a negative PSN, it abandons the check.

Only a missing immediate predecessor $a_1$ triggers a NACK. This rule prevents successive packets from reporting the same loss twice. If 100 is lost and 103 arrives, 103 has already triggered a NACK for 100. When 109 arrives, the receiver sees that 103 has arrived and does not request 100 again, even if 100 is still missing.

\widepic{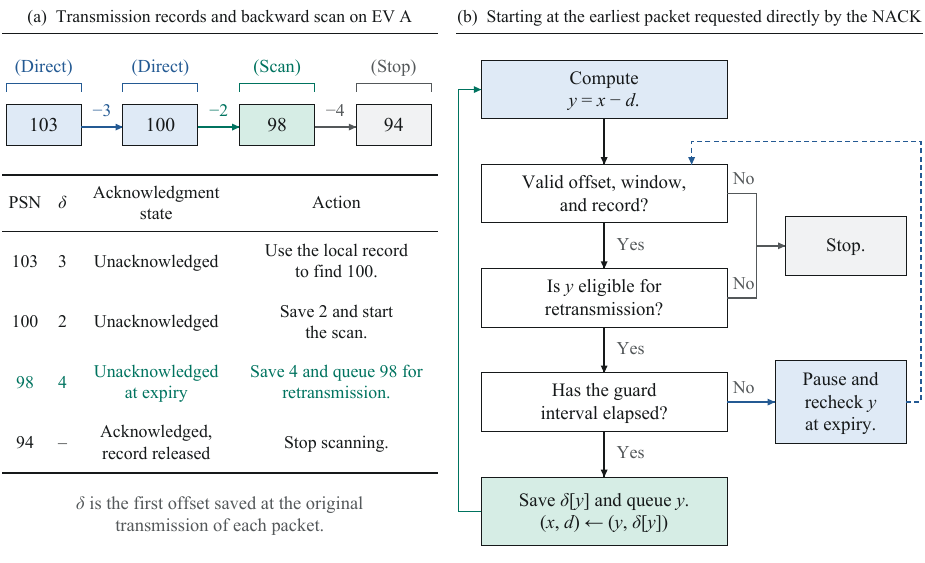}{The scan starts at the earliest packet directly requested by the NACK. (a) Packet 94 precedes the sequence in \fig{architecture} and has been acknowledged. The sender follows 100 to 98 and then 98 to 94. The scan stops because the record for 94 has been released. (b) The current PSN is $x$, its saved first offset is $d=\delta[x]$, and $y$ is the predecessor to check. The dashed line indicates a recheck of the same packet when the guard interval expires.}

\lead{Requesting two retransmissions in one NACK}In reliable unordered delivery (RUD) mode, a UET receiver can request retransmission of one packet using NACK code \texttt{0x1A} (\texttt{UET\_\allowbreak RCVR\_\allowbreak INFER\_\allowbreak LOSS})~\cite{ueslots}. With this code in RUD mode, \texttt{payload} must be zero (UET Tables~3-40 and~3-46), so it cannot carry a second PSN.

AnchorMap puts $a_1$ in \texttt{nack\_psn}. The NACK uses the triggering packet's EV and the source and destination identifiers (\texttt{spdcid} and \texttt{dpdcid}) of its packet delivery context (PDC). The endpoints agree to reuse UET's 8-bit vendor-specific field \texttt{vendor\_code}~\cite{ueslots}, shown in \fig{fields}(b). Setting the most significant bit $u$ requests retransmission of $a_2$ as well. Setting the next bit $s$ requests a backward scan. The lower six bits are reserved for extensions and default to zero. Setting only $u$ requests both packets without a scan.

\lead{Recovering the second PSN at the sender}The NACK returns only $a_1$, but $a_2$ is precisely the immediate predecessor of $a_1$. If $u=1$, the sender uses $a_1$ as the \textbf{anchor}, reads $\delta[a_1]$ from its transmission record, and recovers $a_2$ using
\begin{equation}
 \delta[a_1]=d_2-d_1,\qquad a_2=a_1-\delta[a_1].
 \label{eq:recover}
\end{equation}
For example, the receiver obtains the second predecessor as $109-9=100$. The sender reads $\delta[103]=3$ and obtains the same PSN from $103-3=100$. The NACK therefore needs no offset field.

In Algorithm~\ref{alg:receive}, $c$ is the vendor field with all optional extension bits set to zero. If only 103 is missing, $(u,s)=(0,0)$ and $c=\mathtt{0x00}$. When both 103 and 100 are missing, enabling the scan gives $(1,1)$ (\texttt{0xC0}), and disabling it gives $(1,0)$ (\texttt{0x80}). Both combinations directly request retransmission of two packets.

UET permits implementations to ignore the vendor field~\cite{ueslots}. The endpoints enable this extension only by mutual agreement for a given RUD PDC. With only \ap{} enabled, the receiver sends a separate standard NACK for each detected loss and the sender does not scan. With \ap{} disabled, the original protocol applies. The NACK does not advance the cumulative acknowledgment. The receiver acknowledges 109 under the usual rules.

\subsection{Backward scanning at the sender}\label{sec:sweep}

After sending 109 in \fig{architecture}, the sender has already updated $H[A]$ to $(109,6)$. How can it now find packet 98? When it first sent 100, the sender stored $100-98=2$ in the transmission record for 100.

\lead{Sender state}UET gives an example of EV-based loss detection~\cite{ueslots}. MRC specifies a transmit window for tracking unacknowledged packets (Table~7-4) but leaves the fast loss detection algorithm to the implementation (Table~6-10)~\cite{mrc}. Neither specifies how to follow predecessor records backward. The MRC NACK (Table~7-3) also lacks the UET NACK code used above. The sending NIC maintains three kinds of state per unidirectional flow.

\begin{enumerate}
\item \textbf{History table $H$.} Each EV indexes the 32-bit PSN and first offset of the most recently sent original packet on that EV. A set valid bit permits PSN zero. A zero offset simply means that the next packet cannot use this entry to identify a second predecessor.
\item \textbf{Transmission record table $Q$.} For each unacknowledged packet $x$, the sender stores an additional 12-bit first offset $\delta[x]$. The table length $N$ must cover the PSN span of all unacknowledged packets. The sender indexes the table by $x\bmod N$ and checks the PSN, flow identifier, and direction. Retransmission does not overwrite the offset. Acknowledgment releases the record. Releasing $Q[x]$ leaves the offset stored in $H$ intact.
\item \textbf{Scan progress.} Each task stores the flow identifier, direction, anchor, current PSN $x$, a copy $d$ of the offset, and the next check time. The sender saves $d$ before queuing $x$ for retransmission, so it need not read $Q[x]$ again.
\end{enumerate}

\lead{NACK processing}The sender identifies the transmit window from the PDC and direction. It ignores the request if \texttt{nack\_psn} lies outside that window. Otherwise, it looks up the record for that PSN. A packet is eligible only if its record is valid, it is unacknowledged, it is not already queued for retransmission, and it has never been retransmitted. Duplicate NACKs cannot start a second scan for the same anchor.

Once $a_1$ passes these checks, the sender reads $\delta[a_1]$ before queuing $a_1$ for retransmission. If $u=1$, the sender also recovers $a_2$ using~\eqref{eq:recover}. If the offset is zero, the subtraction would yield a negative PSN, or $a_2$ fails the eligibility checks, the sender handles only the anchor. Otherwise, it saves $\delta[a_2]$ before queuing $a_2$.

Only if both direct requests are valid and $s=1$ does the sender start a scan at the earlier packet $a_2$, checking its immediate predecessor first. For $s=0$, processing ends after the direct requests.

Even when the scan queue is full, the sender handles all valid direct requests. Both types of retransmission share the existing transmit queue and congestion control mechanism and can use a different path. An acknowledgment received before transmission cancels the corresponding retransmission.

\lead{Scan and stopping conditions}As shown in \fig{sweep}(b), the sender uses the saved offset $d=\delta[x]$ to compute the next packet to check,
\begin{equation}
 y=x-d .
 \label{eq:step}
\end{equation}
The scan stops immediately if $d=0$, if $y$ is negative or outside the window, if ordering cannot be guaranteed, or if the recorded PSN or flow identifier does not match. It also stops if $y$ has been acknowledged, its record has been released, or it has already been queued for retransmission or retransmitted. The sender never skips such a record to search further back.

If these checks pass, the sender checks the guard interval. Let $t_{\mathrm{send}}(y)$ be the original transmission time of packet $y$, $t_{\mathrm{now}}$ the current time, and $T_{\mathrm{guard}}$ the guard interval. A packet found by the scan can enter the retransmission queue only if
\begin{equation}
 t_{\mathrm{now}}-t_{\mathrm{send}}(y)\ge T_{\mathrm{guard}} .
 \label{eq:guard}
\end{equation}
If the interval has not elapsed, the sender suspends the task and rechecks the same packet at expiry. An acknowledgment for $y$ during this interval ends the scan.

If 98 is still eligible at expiry, the sender saves $\delta[98]=4$ and queues 98 for retransmission. The next step reaches $98-4=94$. The scan stops because 94 has been acknowledged. Acknowledgment delays longer than the guard interval can still cause redundant retransmissions.

In this example, the sender can schedule a retransmission of 98 while the retransmissions of 103 and 100 are still in flight. If the receiver checked only the predecessor of each retransmission as it arrived, it would have to wait for the retransmitted copy of 100 to discover the loss of 98. The scan avoids that wait at the cost of storing the first offset of each unacknowledged packet.

%% file: overhead_and_correctness_analysis.tex
\section{Overhead and Correctness Analysis}\label{sec:analysis}

AnchorMap records predecessor information on each original transmission. The sender consults these records for recovery only in response to loss reports. We quantify the two costs in \sref{cost} and analyze direct loss detection, scan frequency, and the reach of a single feedback message in \sref{bounds}.

\subsection{Sender lookups, state, and header overhead}\label{sec:cost}

\lead{Auxiliary sender lookups}From the packet that triggered the ACK and those acknowledged by set bits in the SACK bitmap, \sender{} selects $r$ newly acknowledged original packets that have never been retransmitted. It partitions them into $k$ groups by EV. For each EV it looks for unacknowledged packets with PSNs below the largest PSN in that group. If the sender checks $c$ candidates, it performs $r+k+c$ auxiliary lookups in total, comprising $r$ EV reads, $k$ lookups in the sets of unacknowledged packets, and $c$ candidate checks.

Neither \psnpath{} nor AnchorMap performs these lookups on ordinary ACKs. We count one lookup for each packet checked in a direct request and one for each scan step, including checks that stop the scan and rechecks when a guard interval expires. The count excludes routine acknowledgment processing, receiver bitmap lookups, and history maintenance.

\lead{Storage}Consider a unidirectional flow using $K$ EVs. Each entry in $H$ contains a 16-bit EV, a 32-bit PSN, a 12-bit first offset, one valid bit, and three reserved bits, for a total of 64 bits. Each of the $N$ entries in $Q$ gains a 12-bit first offset. The additional storage is
\begin{equation}
 S_{\mathrm{tx}}=64K+12N\quad\text{bits}.
 \label{eq:state}
\end{equation}
For $K=256$ and $N=4096$, $H$ occupies 2~KiB and the additional fields in $Q$ occupy 6~KiB, for a total of 8~KiB per direction. The receiver reuses the existing bitmap and duplicate detection results. This estimate excludes additional alignment padding, error-correction bits, feedback queues, and scan progress.

\lead{Data header overhead}Including the eight reserved bits, \ap{} occupies 4~bytes, about $0.096\%$ of a 4,150-byte packet. For a fixed maximum transmission unit (MTU), the maximum payload decreases by 4~bytes. The relative overhead is higher for short packets.

\lead{NACK header overhead}Reusing the existing UET vendor-specific field keeps the PDS NACK header at 16~bytes. The additional header overhead is zero bytes.

\subsection{Correctness and recovery conditions}\label{sec:bounds}

\lead{Correctness of direct loss detection}Assume the ordering conditions of \sref{ordering}, a sender that indexes the history table by the full EV and updates it in order, and intact headers. Every original packet for which the receiver directly requests retransmission has then been lost.

Just before $p$ is sent, a valid $H[e_p]$ holds the PSN $a_1$ of the last original packet on that EV and its first offset. If $a_2$ exists and $p-a_2\le4095$, both $p-a_1$ and $a_1-a_2$ fit in 12 bits. By~\eqref{eq:history}, the second offset is $(p-a_1)+(a_1-a_2)=p-a_2$.

A nonexistent predecessor or an out-of-range distance yields a zero field. Every nonzero offset therefore identifies a predecessor satisfying~\eqref{eq:order}. Under the ordering assumption, any predecessor that was not lost must have arrived by the time the receiver checks $p$. Its PSN must therefore be below $F$ or its receive bit must be one. Either case contradicts the missing-packet predicate in Algorithm~\ref{alg:receive}.

The receiver directly requests each packet at most once. If a packet is reported as the second predecessor, its immediate successor was itself lost and cannot report it. Retransmissions do not trigger predecessor checks. The sender must still verify retransmission state in case a NACK is duplicated or a timer expires concurrently.

\lead{Scan frequency}Only the first original packet after a loss run on an EV can trigger a scan for that run. Among $n$ original packets, let $b$ count runs of at least two losses. At most $b/n$ scans start per original packet on average. A scan requires two losses followed by a successful arrival on the same EV. For a fixed EV sequence and independent losses with probability $\rho$ per packet, the expected scan frequency is at most $\rho^2(1-\rho)$.

\lead{Recovery with a single NACK}Suppose $h$ consecutive packets are lost on one EV. Assume that they and the first subsequent original packet $p$ to arrive on that EV satisfy the ordering condition and lie in the same receive window, with $W\le4096$. Suppose all $h$ losses remain unrepaired, the transmission records are intact, the NACK reaches the sender, the scan can run, and each lost packet is eligible for retransmission when checked. A single NACK then suffices to queue all $h$ packets for retransmission.

By~\eqref{eq:widths}, any two PSNs in the window differ by at most 4095. For $h=1$, the receiver directly requests $a_1$. For $h\ge2$, it directly requests the last two lost packets and sets $s=1$ with scanning enabled. Each of the remaining $h-2$ packets is within a 12-bit offset of its immediate successor on the same EV. Starting at $a_2$, the sender can therefore reach them one by one using~\eqref{eq:step}.

Recovery may still depend on the underlying transport's retransmission timer if a required distance exceeds the encoding range, an EV falls out of use and no successor arrives, a NACK is lost, a transmission record has been released, or a retransmission is itself lost.

%% file: experimental_evaluation.tex
\section{Experimental Evaluation}\label{sec:eval}

The analysis in \sref{bounds} shows that a direct request suffices for an isolated loss and that only consecutive losses can trigger a scan. We first vary the ACK coalescing threshold to compare redundant retransmissions and lookup costs for sender- and receiver-side detection (\sref{ack}). We then increase the number of consecutive losses to determine how many packets the scan helps retransmit before timeout and how much sooner the flow completes (\sref{burst}).

\lead{Simulation setup}We simulate 64 hosts, 8 leaf switches, and 4 spine switches in UET HTSim~\cite{sim}. Each 400~Gb/s link has a propagation delay of 500~ns. The MTU is 4,150~bytes and each queue holds 128 packets. We use network-signal congestion control (NSCC), disable packet trimming, and set the window to 4,096 packets and the retransmission timeout to $200\us$. The sending NIC performs one auxiliary lookup every $2\,\mathrm{ns}$, switching tasks after four consecutive steps. Each flow supports up to 64 scan tasks. We set $T_{\mathrm{guard}}=20\us$.

\lead{Path selection and statistics}Each flow cycles through $K$ EVs from a random starting point to fix the interval between uses of each EV. Multiple EVs may map to one path. These fixed-rotation results cannot quantify the throughput gain from adaptive path selection. All schemes use the same 30 random seeds. We compute ratios from pooled counts and report arithmetic means for times.

\lead{Simulated and proposed header formats}For each EV, the simulator stores the PSNs of the last two original packets. It also uses 4~bytes for the two offsets, but the second encodes the gap $a_1-a_2$ between predecessors. With fixed rotation, the simulator encodes $(K,K)$ and~\eqref{eq:encode} gives $(K,2K)$. At $K=4$ or 128, both identify $p-K$ and $p-2K$. The simulated NACK adds a 64-bit anchor and a 32-bit descriptor to a 64-byte control packet, totaling 76~bytes. The design in \sref{receiver} saves these 12~bytes by reusing existing fields. We report latencies for the simulated packet sizes. We did not measure latency with the proposed encoding or the throughput of the pipeline in \sref{encoding}.

\subsection{Effect of ACK coalescing on redundant~retransmissions}\label{sec:ack}

In \fig{detection}, packet 104 has arrived but remains unacknowledged. To measure how often this occurs at different coalescing thresholds, we record each packet's receive status when it first passes the retransmission eligibility checks and track whether the sender ultimately retransmits it.

Each run starts 16 simultaneous 8~MiB flows between hosts on different leaf switches. The four uplinks of each leaf carry 200, 120, 40, and 40~Gb/s of background traffic, respectively. We set $K=4$. The destination NIC silently drops original packets of these flows with probability 0.5\%. No run incurs additional losses due to congestion.

We set the ACK timer limit to $5\us$ and the coalescing threshold $M$ to 1, 4, 8, or 16 packets. Explicit ACK requests, final packets, and retransmissions still trigger mandatory ACKs. All configurations use a 64-bit SACK bitmap. At $M=1$, it starts at the triggering packet's PSN. Only the other three configurations share the same rule for selecting the bitmap base (\sref{coalescing}).

\textls[-18]{We compare \sender{}, \psnpath{}, and AnchorMap} over 360 runs. Their data headers occupy 64, 71, and 68~bytes, respectively, so an 8~MiB transfer requires 2,054, 2,057, and 2,056 original packets. \sender{} checks unacknowledged packets as described in \sref{cost}. We use actual arrival times only for retrospective analysis.

We count a retransmission as redundant if the original packet was never lost or if another copy had already arrived by the time the sender retransmitted the packet. We divide this count by the total number of actual retransmissions. We draw 10,000 paired bootstrap samples by resampling seeds with replacement, recompute the ratio of totals for each sample, and report the 2.5th and 97.5th percentiles as a 95\% confidence interval.

\pic{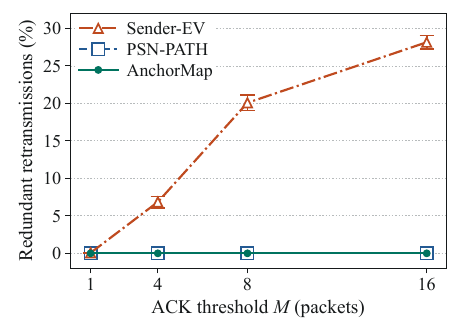}{Fraction of retransmissions that are redundant at each ACK coalescing threshold. Error bars show 95\% confidence intervals. The squares for \psnpath{} and the circles for AnchorMap coincide at zero.}

As \fig{ack} shows, the redundant fraction for \sender{} rises from 0.061\% with per-packet ACKs to 6.84\% at $M=4$, 20.08\% at $M=8$, and 28.15\% at $M=16$. From $M=8$ to $M=16$, the fraction increases in 28 of the 30 paired runs. At $M=16$, the fraction for AnchorMap is 28.15 percentage points lower than for \sender{}, with a 95\% confidence interval of $[27.24,29.05]$ percentage points for the difference.

\begin{table*}[!t]
\centering\small
\caption{Effect of ACK coalescing on retransmissions and auxiliary sender lookups. ACKs are per 100 original packets and lookups per 1,000. Candidate and retransmission counts are totals over 30 runs. The \emph{Arrived} column counts candidates already received but still unacknowledged.}\label{tab:ack}
\setlength{\tabcolsep}{2pt}
\begin{tabular*}{\linewidth}{@{\extracolsep{\fill}}rrrrrrrr@{}}
\toprule
& \multicolumn{4}{c}{\sender{} ACKs and retransmissions} & \multicolumn{3}{c}{Auxiliary sender lookups}\\
\cmidrule(lr){2-5}\cmidrule(l){6-8}
$M$ & ACKs & Candidates & Arrived & Redundant/total & \sender{} & \psnpath{} & AnchorMap\\
\midrule
\tabinput{figures/ackrows}
\bottomrule
\end{tabular*}
\end{table*}

\widepic{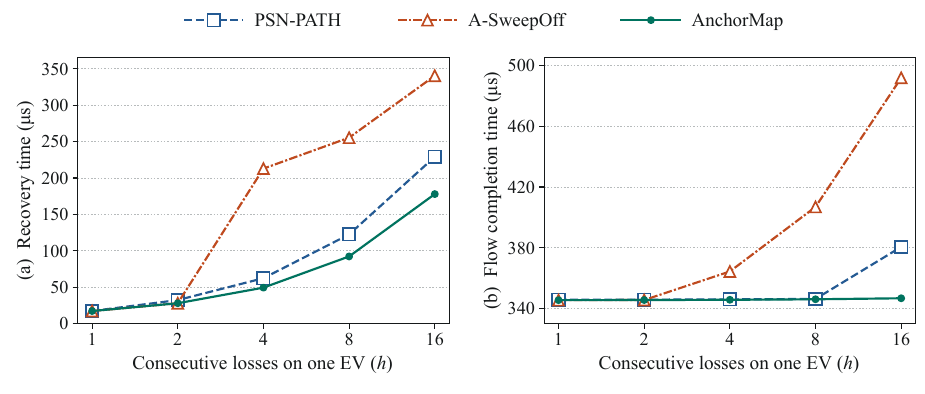}{Recovery time and flow completion time for $h$ consecutive losses on one EV. \off{} disables the sender's backward scan. Recovery time runs from the first lost packet's original transmission until the receiver has all missing packets. Flow completion time runs from flow start until the sender receives acknowledgment of all data. The two AnchorMap variants coincide at $h=1$ and $h=2$.}

\lead{Origin of redundant retransmissions}At each threshold in Table~\ref{tab:ack}, 4,900 original packets are lost with \sender{}. With per-packet ACKs, only three candidates have already arrived. At $M=16$, 2,013 of the 6,908 candidates have arrived. The sender still retransmits 1,920 of them, or 95.38\% of the candidates that have arrived. These packets account for all redundant retransmissions at this threshold.

\lead{Auxiliary sender lookups}As $M$ rises from 1 to 16, \sender{} lookups fall from 1,416.37 to 355.21 per 1,000 original packets, yet the redundant fraction rises. ACK coalescing reduces per-EV searches but leaves more received packets unacknowledged at detection time.

We observe no redundant retransmissions with either receiver-side scheme. With fixed rotation, \psnpath{} locates predecessors at a fixed interval and incurs 4.96 sender lookups per 1,000 original packets. AnchorMap incurs 4.98 to 4.99. At $M=16$, direct requests recover 4,895 of the 4,904 losses with AnchorMap. The other nine require timeouts. At least 4,895 of the 4,927 lookups check direct requests, leaving at most 32 scan steps. These trigger no further retransmissions.

\subsection{Recovering consecutive losses with a backward~scan}\label{sec:burst}

Direct requests recover nearly all losses in the preceding experiment. When more than two consecutive packets on an EV are lost, however, the receiver can directly request only the last two in a single NACK. To determine when the sender retransmits the others, we compare \psnpath{}, AnchorMap with scanning disabled (\off{}), and full AnchorMap.

Each run sends one 16~MiB flow across leaf switches with $K=128$ and $M=8$. We number packets from zero in order of first transmission. Starting with packet 1800, we drop $h$ consecutive original packets on its EV, where $h\in\{1,2,4,8,16\}$. The dropped packets have indices $1800+128j$ for $0\le j<h$. Traffic on the other EVs proceeds normally. We conduct 450 runs across the five values of $h$.

\off{} retains the 68-byte data header, both simulated PSN offsets, and the 76-byte simulated NACK. \psnpath{} checks $p-K$ only if it is at or above the remapping boundary for that slot. In the implementation we evaluate, each 77-byte NACK has identical start and end PSNs and requests one missing packet. When the retransmitted packet arrives, the receiver checks that packet's predecessor. The original protocol allows a NACK to specify a missing range~\cite{psn}. Our results apply only to the implementation that requests one packet per NACK.

\lead{Recovery time and flow completion time}In \fig{burst}, the curves for AnchorMap with and without scanning diverge only when more than two consecutive packets are lost. At $h=1$, AnchorMap checks a single direct request and does not scan. At $h=2$, the sender processes two direct requests and encounters a released record on the first scan step, for a total of three lookups. Disabling the scan therefore has no effect on recovery time in either case.

At $h=4$, disabling the scan leaves the two earliest losses to time out. Recovery time rises from $49.48\us$ to $212.96\us$, yet flow completion time (FCT) increases by only $18.64\us$. The sender still has data to transmit, so part of the wait overlaps with subsequent transmissions. At $h=8$, both \psnpath{} and AnchorMap trigger all retransmissions before timeout. Their recovery times differ by $30.21\us$, but their FCTs differ by only $0.25\us$.

\pic{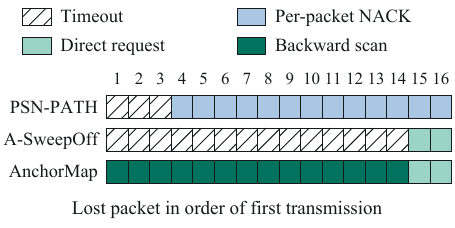}{Trigger of the first actual retransmission of each lost packet at $h=16$. Column 1 is the earliest loss. All 30 runs yield the same sequence of triggers for each scheme.}

\lead{Recovery of 16 consecutive losses}\fig{recovery} lists the 16 lost packets in order of first transmission. \off{} directly requests only the last two packets. The other 14 time out. With \psnpath{}, the receiver checks the predecessor of each retransmission as it arrives. NACKs trigger retransmission of the last 13 packets, while the timers for the earliest three expire first. With AnchorMap, the sender processes the two direct requests in a single NACK and follows the transmission records to find the 14 earlier losses.

Thus, \off{}, \psnpath{}, and AnchorMap trigger 2, 13, and 16 retransmissions before timeout, respectively. Enabling the scan in AnchorMap reduces recovery time from $340.44\us$ to $177.96\us$ and FCT from $491.85\us$ to $346.72\us$. For \psnpath{}, the corresponding times are $229.11\us$ and $380.52\us$. AnchorMap shortens recovery time by $51.15\us$ and FCT by $33.80\us$ relative to \psnpath{}.

With a fixed topology and no background traffic, recovery time and FCT each remain constant across all 30 runs per configuration. At $h=16$, AnchorMap performs 17 auxiliary sender lookups per run. After two direct checks, the scan finds 14 lost packets and stops at a released record. All 420 scan-triggered retransmissions across 30 runs correspond to actual losses. The guard interval has expired at every check, so these results cannot tell us how many redundant retransmissions waiting for an ACK would prevent.

The two metrics in \fig{burst} illustrate why the effect of faster recovery on FCT varies. At $h=4$ and $h=16$, scanning shortens recovery by $163.48\us$ and $162.48\us$, respectively, a difference of only about $1\us$. Yet the corresponding FCT reductions are $18.64\us$ and $145.13\us$. How much sooner a flow finishes also depends on how much of the wait for retransmission overlaps with subsequent data transmission.

%% file: related_work.tex
\section{Related Work}\label{sec:related}

Existing schemes infer loss from the arrival order of later packets, ACK feedback, or explicit notifications from the network. They differ in who can detect a loss first and which devices must participate.

\subsection{Loss detection based on per-path ordering}

\psnpath{} uses logical slots and the first PSN of a segment to determine which packets should have arrived earlier~\cite{psn}. Themis relies on switches to filter NACKs based on the mapping between sequence numbers and paths~\cite{themis}. Ordered Chaos enforces ordering within each subflow and uses probes to help detect losses when no subsequent data packet follows~\cite{chaos}.

MRC may skip an EV, and REPS may reuse one early~\cite{mrc,reps}. AnchorMap records predecessors after path selection, allowing the interval between successive uses of an EV to vary. If the sender stops using that EV, however, the receiver may never see a successor that would reveal the loss.

\subsection{Sender-side detection based on~acknowledgments}

TCP SACK and Falcon report receive state using byte ranges and bitmaps, respectively~\cite{sack,falcon}. To tolerate reordering, TCP RACK uses transmission times to infer loss, while QUIC uses both packet and time thresholds~\cite{rack,quic}. UET also allows the sender to check unacknowledged packets by EV~\cite{ueslots}.

AnchorMap checks at most two predecessors at the receiver. Acknowledgment lag affects only the sender's assessment of earlier packets during a scan. An ACK arriving after the guard interval expires may be too late to prevent a redundant retransmission.

\subsection{Out-of-order reception and explicit loss~notification}

IRN and MP-RDMA track out-of-order arrivals at the receiver~\cite{irn,mprdma}. ORNIC allocates bitmap blocks on demand~\cite{ornic}. Bifrost aggregates receive status in a delayed ACK bitmap to help the sender detect losses~\cite{bifrost}. AnchorMap queries the bitmap directly at the receiver.

With packet trimming, switches preserve the header so that an endpoint can detect a loss on receiving it~\cite{cp,chaos}. Even when the header is also dropped, AnchorMap can detect the loss from a subsequent packet on the same EV.

%% file: conclusion.tex
\section{Conclusion}\label{sec:conclusion}

Adaptive packet spraying can vary the interval between uses of an EV while preserving the order needed to detect losses on that path. AnchorMap records the actual predecessors after path selection so that the receiver can detect losses and use the receive status of the second predecessor to decide when to initiate a backward scan.

In simulations with fixed round-robin spraying and an ACK coalescing threshold of 16 packets, 28.15\% of \sender{} retransmissions are redundant. Neither receiver-side scheme incurs any redundant retransmissions. With 16 consecutive losses, enabling the scan reduces flow completion time by $145.13\us$. A sender that avoids a congested path may also delay the arrival of a successor on the same EV. The effect on recovery latency under adaptive path selection remains to be evaluated.